\documentclass{jfp-epi}
\setkeys{jfp-epi.cls}{review=false}
\usepackage{mathtools}
\usepackage{booktabs,array}
\usepackage{tikz}
\usetikzlibrary{arrows.meta,positioning,calc,automata}
\numberwithin{equation}{section}
\setcopyright{none}
\newcommand{\State}{\mathsf{State}}
\newcommand{\mapM}{\mathsf{mapM}}
\newcommand{\kc}{\mathbin{\texttt{>=>}}}
\newcommand{\E}{\mathcal{E}}
\newcommand{\F}{\mathcal{F}}
\newcommand{\eps}{\varepsilon}
\newcommand{\NL}{\mathsf{NL}}
\newcommand{\NP}{\mathsf{NP}}
\newcommand{\coNP}{\mathsf{coNP}}
\newcommand{\PSPACE}{\mathsf{PSPACE}}
\newcommand{\EXPSPACE}{\mathsf{EXPSPACE}}
\newcommand{\idle}{\mathsf{idle}}
\newcommand{\seed}{\mathsf{seed}}
\newcommand{\good}{\mathsf{good}}
\newcommand{\bad}{\mathsf{bad}}
\newcommand{\End}{\mathord{!}}

\begin{document}

\title{When do stateful traversals fuse?}

\author{Lihui Dong}
\orcid{0000-0002-7509-0974}
\affiliation{%
  \institution{Xi'an Precision Machinery Research Institute Kunming Branch}
  \city{Kunming}
  \country{China}
  \authoremail{dlh1997999@163.com}
}

\author{Zhuo Li}
\authornote{Corresponding author.}
\orcid{0009-0005-5465-4071}
\affiliation{%
  \institution{Institute of Scientific and Technical Information of China}
  \city{Beijing}
  \country{China}
  \authoremail{liz@istic.ac.cn}
}

\begin{abstract}
Gibbons and Oliveira proved that two monadic traversals fuse, \(\mapM f\kc\mapM g=\mapM(f\kc g)\), when the monad is commutative. The state monad is not commutative, so for stages that share a state the equation has to be checked pipeline by pipeline. We ask how hard this check is. Each stage is a total function given by a table over a finite state set and finite element types, and the two programs must return the same list and the same final state. An unsafe pipeline of \(r\) stages over \(m\) states has a counterexample of length at most \(2m^r-1\), a breadth-first search finds a shortest one, and for every fixed \(r\geq2\) safety at a given initial state is \(\NL\)-complete. If every element type is a singleton, safety is \(\coNP\)-complete, also for pipelines described by straight-line grammars. For binary elements there is a fixed library of stages over a fixed state set for which safety is \(\PSPACE\)-complete, and \(\EXPSPACE\)-complete for pipelines described by grammars; the lower bounds come from the word problem of an automaton group. Two stages over two states generate pipelines with \(2t+1\) stages whose shortest counterexamples have length exactly \(2^t\). One of these stages commutes with itself but does not fuse with itself, a counterexample of minimal size to the conjecture of Gibbons and Oliveira that commuting Kleisli arrows fuse; over two states and two letters the conjecture fails for 156 of the 256 stages. Three idempotent stages over four states fuse in pairs but not together, and no three stages over three states with singleton elements behave this way. Bounded testing, commutation and pairwise checks therefore cannot validate the fusion of stateful traversals, whereas an exact check is tractable for a fixed number of stages.
\end{abstract}

\maketitle

\section{Introduction}
\label{sec:intro}

Fusion merges successive traversals of a data structure into one. For pure list functions the law \(\mathsf{map}\,g\circ\mathsf{map}\,f=\mathsf{map}\,(g\circ f)\) holds unconditionally, and deforestation, short-cut fusion and stream fusion apply it and its generalisations automatically~\citep{Wadler1990,Gill1993,Coutts2007}. For monadic traversals the corresponding law needs a premise. \citet{GibbonsOliveira2009} proved that traversals with bodies \(f::a\to m\,b\) and \(g::b\to m\,c\) fuse,
\begin{equation}
\mapM f\kc\mapM g\;=\;\mapM(f\kc g),
\label{eq:question}
\end{equation}
when the monad \(m\) is commutative, and \citet{Jaskelioff2012} derived the same law from their axioms for traversals. Gibbons and Oliveira also showed that the premise cannot be dropped: two stateful bodies, one doubling an integer counter and one incrementing it, give the two sides of~\eqref{eq:question} different final counters. They stated the law with \(\mathsf{traverse}\) and with Kleisli composition written from right to left; for lists in a monad, \(\mathsf{traverse}\) coincides with \(\mapM\), and \((\kc)\) is Kleisli composition written from left to right.

The state monad is the standard example of a monad that is not commutative, and many traversals need it: numbering the elements of a list, computing running sums and splitting a stream into tokens all pass a state from one element to the next. A compiler that fuses a pipeline of such traversals, or a programmer who wants to rely on~\eqref{eq:question} for particular bodies, has to check the equation for the bodies at hand. This is an instance of translation validation~\citep{Pnueli1998,Necula2000}, which checks one source program against one proposed target instead of proving a rule valid for all programs. The central question of this paper is how hard this check is. We study it for bodies \(f_i::A_{i-1}\to\State\,S\,A_i\) that are total functions given by tables over a finite state set \(S\) and finite element types \(A_i\), and we compare the two sides of~\eqref{eq:question} on the returned list and on the final state. Each instance is finite, but lists are unbounded, so even decidability needs an argument.

A Boolean state already separates the two sides. In the following Haskell code, \texttt{parity} records the parity of the elements seen so far and returns each element unchanged, and \texttt{flipIfOdd} complements an element exactly when the recorded parity is odd.
\begin{verbatim}
parity, flipIfOdd :: Bool -> State Bool Bool
parity    x = do { p <- get; put (p /= x); return x }
flipIfOdd x = do { p <- get; return (p /= x) }

runState ((mapM parity >=> mapM flipIfOdd) [True, True]) False
  == ([True, True], False)
runState (mapM (parity >=> flipIfOdd) [True, True]) False
  == ([False, True], False)
\end{verbatim}
Both sides end with the state \texttt{False}, so a check that compares only final states accepts this incorrect fusion. Here a list of length two exposes the error. Section~\ref{sec:witness} gives pipelines built from two stages over two states in which the shortest such list has length \(2^t\).

Our answer depends on three features of the pipeline: the number of stages, whether the elements passed between stages carry information, and whether the sequence of stages is written out or described with sharing. We say that a pipeline is safe at \(s_0\) if the two sides of~\eqref{eq:question} return the same list and the same final state on every input list when started at \(s_0\), and uniformly safe if it is safe at every state; Section~\ref{sec:model} gives the precise definitions. By singleton elements we mean that every element type, including the input and output types, has exactly one element.

\begin{theorem}
\label{thm:main}
Let \(P\) be a pipeline of \(r\) stages over a state set with \(m\) elements, given by its tables.
\begin{enumerate}
\item[(a)] If \(P\) is unsafe at some state, it has a counterexample of length at most \(2m^r-1\), and a breadth-first search finds a shortest counterexample with \(O(r\,|A_0|\,m^{2r})\) table lookups. For every fixed \(r\geq2\), deciding safety at a given state is \(\NL\)-complete; uniform safety is in \(\NL\) for every fixed \(r\) and \(\NL\)-complete for every fixed \(r\geq3\).
\item[(b)] For singleton elements, safety is \(\coNP\)-complete, both for explicit sequences of stages and for sequences described by acyclic straight-line grammars. For a fixed state set it is decidable in linear time.
\item[(c)] There is a fixed state set and a fixed library of stages over a binary element type for which safety of explicit sequences is \(\PSPACE\)-complete and safety of sequences described by acyclic straight-line grammars is \(\EXPSPACE\)-complete. Both bounds remain valid when only the returned list is observed.
\end{enumerate}
\end{theorem}

The second theorem shows that three shortcuts fail: testing lists up to a fixed length, requiring the bodies to commute, and checking the pipeline two stages at a time.

\begin{theorem}
\label{thm:obstructions}
\begin{enumerate}
\item[(a)] There are two stages \(R\) and \(T\) over the state set \(\{0,1\}\) such that, for every \(t\geq1\), the pipeline \(R(TR)^t\) has a shortest counterexample of length exactly \(2^t\); a straight-line grammar of size \(O(n)\) over \(R\) and \(T\) describes a pipeline whose shortest counterexample has length exactly \(2^{2^n}\).
\item[(b)] The stage \(T\), like every stage, commutes with itself, but the pipeline \(TT\) is unsafe at both states, with a counterexample of length two. Over the state set \(\{0,1\}\) and the element type \(\{a,b\}\), 156 of the 256 stages are not uniformly safe when fused with themselves.
\item[(c)] There are three idempotent stages over four states with singleton elements such that every ordered pair of them is uniformly safe, while the pipeline of all three is unsafe on a list of length two. No three stages over at most three states with singleton elements have this property.
\end{enumerate}
\end{theorem}

Part (b) concerns the conjecture of \citet[Section~5.4]{GibbonsOliveira2009} that the fusion law holds in every monad whenever the bodies commute. \citet[Appendix~A.2]{GibbonsBird2012} refuted it with two mutually inverse bodies over a state that holds a stream of labels. The stage \(T\) gives a counterexample with one bit of state. It differs in the returned list, so a caller that discards the final state still observes it, and it is minimal in the number of states, letters and list positions. The census in part (b) shows that the conjecture fails for most stages over two states and two letters. Table~\ref{tab:classification} summarises the complexity results.

\begin{table}[t]
\centering
\small
\begin{tabular}{@{}>{\raggedright}p{0.40\linewidth}>{\raggedright}p{0.25\linewidth}>{\raggedright\arraybackslash}p{0.25\linewidth}@{}}
\toprule
Setting & Explicit sequence & Sequence with acyclic sharing \\
\midrule
One stage & Always safe & --- \\
Fixed \(r\geq2\), given initial state & \(\NL\)-complete & --- \\
Fixed \(r=2\), all initial states & in \(\NL\); lower bound open & --- \\
Fixed \(r\geq3\), all initial states & \(\NL\)-complete & --- \\
Singleton elements, state table as input & \(\coNP\)-complete & \(\coNP\)-complete \\
Fixed state set, singleton elements & Linear time & Linear time \\
Fixed library over a fixed state set, binary elements & \(\PSPACE\)-complete & \(\EXPSPACE\)-complete \\
\bottomrule
\end{tabular}
\caption{Complexity of deciding whether a pipeline of stateful traversals fuses. The last three rows hold both for a given initial state and for all initial states. The constants in the linear-time bounds depend on the fixed state set. \(\NL\)-completeness is under logspace reductions; the other completeness results are under polynomial-time reductions.}
\label{tab:classification}
\end{table}

Several ingredients have antecedents, which we credit where they are used. \citet{Imanishi2018} guess the state at a loop boundary in a nondeterministic transformation that preserves partial correctness; we use the same idea to decide exact equality of two deterministic programs, and comparing one automaton for each side gives the bound \(2m^r-1\). The binary lower bounds rely on the theorems of \citet{WaechterWeiss2023} on word problems; our prefix lifting keeps the binary element type and removes every difference in the final state. The two-state family in part (a) adapts an automaton of \citet[Proposition~4]{DAngeli2017}. The new results are the classification itself, the constructions that transfer these tools to the semantics of~\eqref{eq:question}, and the counterexamples of Theorem~\ref{thm:obstructions}.

The rest of this paper is structured as follows. Section~\ref{sec:model} defines stateful traversals and the two schedules. Section~\ref{sec:criterion} proves part (a) of Theorem~\ref{thm:main}, Section~\ref{sec:singleton} part (b), and Section~\ref{sec:binary} part (c). Section~\ref{sec:witness} constructs the long counterexamples of Theorem~\ref{thm:obstructions}(a), and Section~\ref{sec:obstructions} proves parts (b) and (c) and shows that some pipelines have no one-pass implementation with bounded storage. Section~\ref{sec:related} discusses related work, and Section~\ref{sec:conclusion} draws consequences for fusion rules and lists open problems.

\section{Stateful traversals and their schedules}
\label{sec:model}

Fix a nonempty finite state set \(S\), with \(m=|S|\), and nonempty finite element types \(A_0,\ldots,A_r\). A stage is a body \(f_i::A_{i-1}\to\State\,S\,A_i\) whose only effects are reading and writing the state. We identify it with its table
\begin{equation}
f_i:S\times A_{i-1}\longrightarrow S\times A_i,
\qquad 1\leq i\leq r,
\label{eq:stage}
\end{equation}
which lists the state first. Such a table is a deterministic letter-to-letter Mealy machine with state set \(S\). Following the literature on automata, we also call a list a word and its elements letters.

For a stage \(f:S\times A\to S\times B\), its traversal \(\widehat f:S\times A^*\to S\times B^*\) is the table form of \(\mapM f\):
\begin{equation}
\begin{aligned}
\widehat f(s,\eps)&=(s,\eps),\\
\widehat f(s,aw)&=(t,bv)
&&\text{when }f(s,a)=(s',b)\text{ and }\widehat f(s',w)=(t,v).
\end{aligned}
\label{eq:traversal}
\end{equation}
All lists are finite and all stages are total, so \(\widehat f\) is total and preserves length.

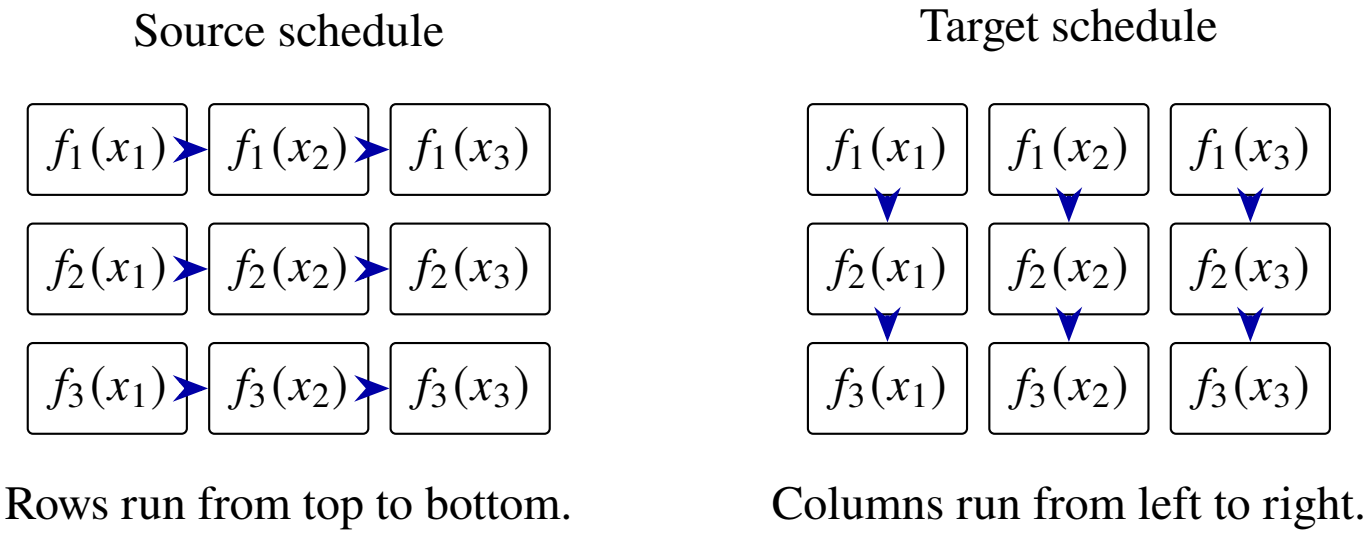
\begin{figure}[t]
\centering
\begin{tikzpicture}[x=1.20cm,y=0.79cm,>=Stealth,cell/.style={draw,rounded corners=1pt,minimum width=10mm,minimum height=6mm,font=\small}]
\foreach \z/\p/\title in {A/0/{Source schedule},B/4.3/{Target schedule}} {
  \node[font=\small] at (\p+1,1.0) {\title};
  \foreach \i in {1,2,3} {
    \foreach \j in {1,2,3} {
      \node[cell] (\z\i\j) at (\p+\j-1,1-\i) {$f_{\i}(x_{\j})$};
    }
  }
}
\foreach \i in {1,2,3} {
  \draw[->,blue!65!black,thick] (A\i1) -- (A\i2);
  \draw[->,blue!65!black,thick] (A\i2) -- (A\i3);
  \draw[->,blue!65!black,thick] (B1\i) -- (B2\i);
  \draw[->,blue!65!black,thick] (B2\i) -- (B3\i);
}
\node[font=\small,align=center] at (1,-3.0) {Rows run from top to bottom.};
\node[font=\small,align=center] at (5.3,-3.0) {Columns run from left to right.};
\end{tikzpicture}
\caption{The order in which the shared state visits the stage calls of a three-stage pipeline on a list of length three. A label gives the stage and the list position; a later stage receives the output of the preceding stage at that position.}
\label{fig:schedules}
\Description{The source schedule runs each stage over the whole list before the next stage; the target schedule runs all stages on one element before moving to the next.}
\end{figure}

A pipeline is a sequence of stages \(P=f_1\cdots f_r\). Its source schedule \(\E_P\) is \(\mapM f_1\kc\cdots\kc\mapM f_r\), which completes the traversal of each stage before the next one starts, and its target schedule \(\F_P\) is \(\mapM(f_1\kc\cdots\kc f_r)\), which runs all stages on one element before it moves to the next:
\begin{equation}
\begin{aligned}
\E_P&=\widehat f_r\circ\cdots\circ\widehat f_1,\\
h_P&=f_r\circ\cdots\circ f_1,\\
\F_P&=\widehat{h_P}.
\end{aligned}
\label{eq:semantics}
\end{equation}
Composition in~\eqref{eq:semantics} threads the state as well as the elements, so \(h_P\) is the table of \(f_1\kc\cdots\kc f_r\). The empty pipeline denotes the identity, and the empty list leaves the state unchanged under every pipeline. Figure~\ref{fig:schedules} shows the order in which the two schedules visit the stage calls.

\begin{definition}
A pipeline \(P\) is \emph{safe at \(s_0\)}, or \emph{fuses} at \(s_0\), if \(\E_P(s_0,w)=\F_P(s_0,w)\) for every \(w\in A_0^*\). It is \emph{uniformly safe} if it is safe at every \(s_0\in S\). A \emph{counterexample} is a word, together with an initial state when that state is not fixed, on which the two returned pairs differ.
\end{definition}

The two conventions correspond to two uses of a fusion rule. Uniform safety is the equality of the two functions \(\E_P,\F_P:S\times A_0^*\to S\times A_r^*\), so it justifies replacing one program by the other in any context whose meaning is given compositionally in the \(\State\,S\) monad. Conversely, a context that sets the state to \(s\), runs the pipeline on \(w\) and compares the returned pair with \(\E_P(s,w)\) distinguishes the two programs whenever \((s,w)\) is a counterexample. Safety at one initial state suffices for callers that initialise the state immediately before running the pipeline.

The tables of the stages are part of the input of the decision problem unless a fixed library is specified. Table entries are indices of states and letters, and our space bounds include the storage needed to read these indices and scan the tables.

A pipeline may use one fragment several times, and the fragment may itself repeat a smaller fragment. Straight-line grammars describe such reuse. A straight-line grammar has a start variable and acyclic productions of the forms \(X=f\), \(X=YZ\) and, if needed, \(X=\eps\), where \(f\) is a stage, each of \(Y\) and \(Z\) is a variable or a stage, and the element types match. Every variable expands to one sequence of stages, and each occurrence of a variable runs its expansion with the state supplied at that occurrence. For instance, the productions \(X=TR\), \(Y=XX\) and \(P=RY\) describe the pipeline \(RTRTR\) of Section~\ref{sec:witness}. Each concatenation at most doubles the length of an expansion, so a grammar with \(n\) concatenation productions expands to at most \(2^n\) stages. Complexity is measured in the binary encoding length \(N\) of the productions and the tables. When we count grammar size, we count productions and occurrences of symbols on right-hand sides. The linear-time bounds process the productions in topological order on a word-RAM with words of \(O(\log(N+2))\) bits.

\section{An exact finite criterion}
\label{sec:criterion}

The empty pipeline is safe, so throughout this section \(r\geq1\). The difficulty is that a later traversal of the source schedule starts in a state that depends on the whole preceding traversal. If we guess these boundary states in advance, all stages can run side by side at the same list position, and a test at the end of the list confirms whether the guess was correct.

\begin{figure}[t]
\centering
\begin{tikzpicture}[x=1.45cm,y=0.95cm,>=Stealth,font=\small,cell/.style={draw,rounded corners=1pt,minimum width=8mm,minimum height=5mm}]
\foreach \i/\ini/\fin in {1/{s_0}/{p_1\overset{?}{=}b_1},2/{b_1}/{p_2\overset{?}{=}b_2},3/{b_2}/{p_3}} {
  \node[anchor=east] (L\i) at (0.45,-\i) {$p_{\i}\colon\ \ini$};
  \foreach \j in {1,2,3,4} {\node[cell] (C\i\j) at (\j,-\i) {$f_{\i}$};}
  \draw[->,thick,blue!65!black] (L\i) -- (C\i1);
  \foreach \j/\k in {1/2,2/3,3/4} {\draw[->,thick,blue!65!black] (C\i\j) -- (C\i\k);}
  \node[anchor=west] (R\i) at (4.55,-\i) {$\fin$};
  \draw[->,thick,blue!65!black] (C\i4) -- (R\i);
}
\foreach \j in {1,2,3,4} {
  \node (X\j) at (\j,-0.15) {$a_{\j}$};
  \draw[->] (X\j) -- (C1\j);
  \draw[->] (C1\j) -- (C2\j);
  \draw[->] (C2\j) -- (C3\j);
  \node[cell] (Q\j) at (\j,-4.6) {$h_P$};
  \node at (\j,-3.8) {$\overset{?}{=}$};
}
\node[anchor=east] (Lq) at (0.45,-4.6) {$q\colon\ s_0$};
\draw[->,thick,blue!65!black] (Lq) -- (Q1);
\foreach \j/\k in {1/2,2/3,3/4} {\draw[->,thick,blue!65!black] (Q\j) -- (Q\k);}
\node[anchor=west] (Rq) at (4.55,-4.6) {$q\overset{?}{=}p_3$};
\draw[->,thick,blue!65!black] (Q4) -- (Rq);
\end{tikzpicture}
\caption{The construction with guessed boundary states for three stages and four letters. Each row simulates one traversal of the source schedule, started at \(s_0\) or at a guessed boundary state, and all rows advance by one letter per column. The register \(q\) runs the target schedule on the same letters. A word is a counterexample when every row ends at the guessed boundary and the output letters or the final states of the last two rows differ.}
\label{fig:boundary}
\Description{Three rows of stage cells, one per traversal, start at the initial state or at guessed boundary states and advance together; a fourth row runs the fused stage.}
\end{figure}
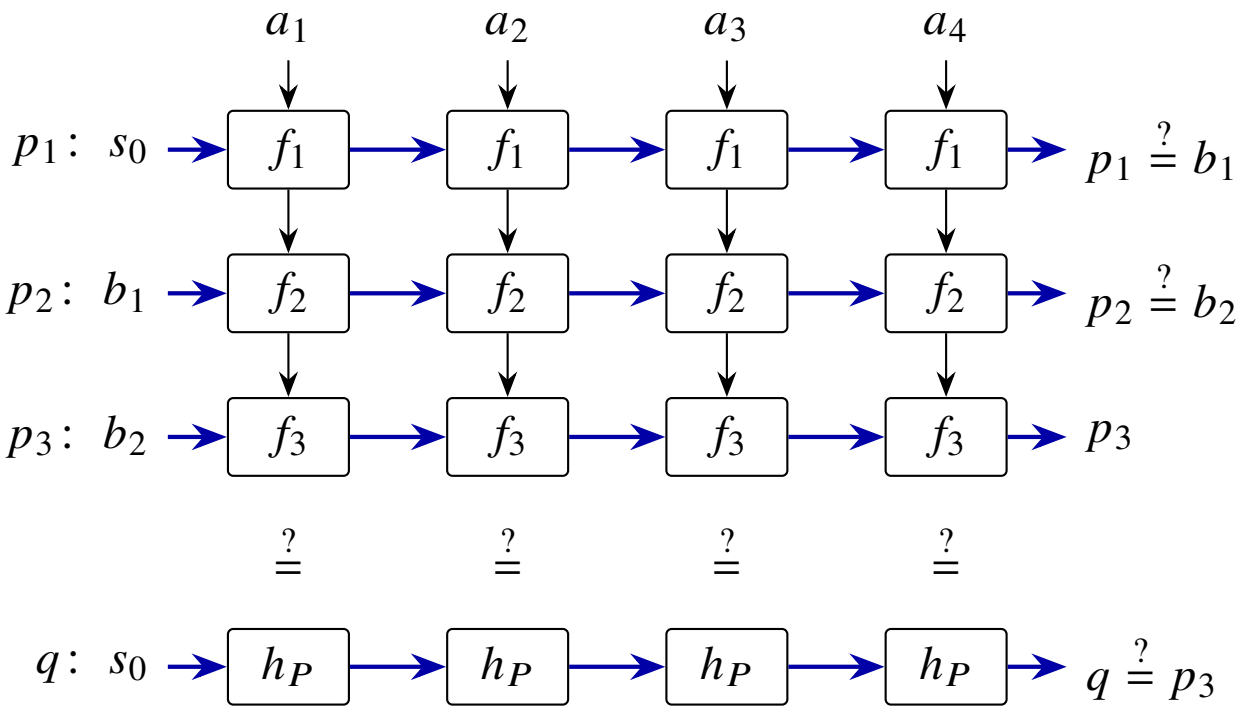

Fix an initial state \(s_0\) and a tuple \(b=(b_1,\ldots,b_{r-1})\in S^{r-1}\) of guessed boundary states. Initialise the registers
\begin{equation}
(p_1,\ldots,p_r,q,d)=(s_0,b_1,\ldots,b_{r-1},s_0,0).
\label{eq:registers}
\end{equation}
Register \(p_i\) simulates the traversal of stage \(i\) in the source schedule, register \(q\) simulates the target schedule, and the bit \(d\) records whether the output letters of the two schedules have differed. Figure~\ref{fig:boundary} shows the construction for three stages. On an input letter \(a\), the registers are updated by
\begin{equation}
\begin{aligned}
a_0&=a,&(p_i',a_i)&=f_i(p_i,a_{i-1})\quad(1\leq i\leq r),\\
(q',c)&=h_P(q,a),&
d'&=d\lor[a_r\ne c].
\end{aligned}
\label{eq:product-step}
\end{equation}
Here \([C]\) is \(1\) if the condition \(C\) holds and \(0\) otherwise. At the end of the input, the run accepts a counterexample when
\begin{equation}
\bigwedge_{i=1}^{r-1}(p_i=b_i)
\quad\text{and}\quad
\bigl(d=1\ \text{or}\ p_r\ne q\bigr).
\label{eq:product-accept}
\end{equation}

\begin{lemma}[Boundary consistency]
\label{lem:boundary}
A word is a counterexample at \(s_0\) if and only if the construction~\eqref{eq:registers}--\eqref{eq:product-accept} accepts it for some \(b\). For every word, exactly one tuple \(b\) satisfies the boundary equalities.
\end{lemma}

\begin{proof}
Register \(p_1\) starts at \(s_0\), so its run is the actual first traversal, and the letters it emits are the letters that register \(p_2\) reads. If \(p_1=b_1\) at the end, the simulated second traversal starts in the actual final state of the first traversal and is therefore the actual second traversal. Induction over the stages gives the same statement for every \(p_i\). The output word of the source schedule is then the stream of letters \(a_r\), and its final state is \(p_r\). Register \(q\) follows the definition of \(\F_P\). Condition~\eqref{eq:product-accept} therefore states exactly that the actual returned pairs differ.

Conversely, the actual source schedule determines the final state of each intermediate traversal. Choosing these states as \(b_1,\ldots,b_{r-1}\) makes the simulated traversals actual by the same induction, so a difference is accepted. The first boundary is forced by the first traversal, the second by the second traversal started at that boundary, and so on; hence the consistent tuple is unique. On the empty word every boundary must equal \(s_0\), and the condition on differences is false.
\end{proof}

\subsection{A safe example: three parity scans}
\label{sec:scans}

Before we bound the length of counterexamples, we apply the criterion to a pipeline that is safe although every stage updates the state and every output depends on it. Let \(S=\{0,1\}^3\), with components \((u,v,z)\), and let every element type be \(\{0,1\}\). Each stage reads and writes its own component of the state and emits the updated value:
\begin{equation}
\begin{aligned}
f_1((u,v,z),a)&=((u\oplus a,v,z),u\oplus a),\\
f_2((u,v,z),b)&=((u,v\oplus b,z),v\oplus b),\\
f_3((u,v,z),c)&=((u,v,z\oplus c),z\oplus c).
\end{aligned}
\label{eq:local-scans}
\end{equation}
Here \(\oplus\) is exclusive-or. The traversal \(\widehat f_1\) produces the running parities of the input, \(\widehat f_2\) the running parities of that result, and \(\widehat f_3\) repeats the operation once more.

Fix an initial state \(s_0=(u_0,v_0,z_0)\) and an input \(w=a_1\cdots a_n\). Define, for \(1\leq j\leq n\),
\begin{equation}
u_j=u_{j-1}\oplus a_j,
\qquad
v_j=v_{j-1}\oplus u_j,
\qquad
z_j=z_{j-1}\oplus v_j.
\label{eq:scan-prefix}
\end{equation}
Choose the boundary tuple
\begin{equation}
b_1=(u_n,v_0,z_0),
\qquad
b_2=(u_n,v_n,z_0).
\label{eq:scan-boundaries}
\end{equation}
After the criterion has read the first \(j\) letters, its registers satisfy
\begin{equation}
\begin{aligned}
p_1&=(u_j,v_0,z_0),&
p_2&=(u_n,v_j,z_0),\\
p_3&=(u_n,v_n,z_j),&
q&=(u_j,v_j,z_j),&d&=0.
\end{aligned}
\label{eq:scan-invariant}
\end{equation}
The initialisation establishes~\eqref{eq:scan-invariant} for \(j=0\). At the next position the three stage registers emit \(u_{j+1}\), \(v_{j+1}\) and \(z_{j+1}\), and the register \(q\) performs the same three updates and also emits \(z_{j+1}\); this proves the invariant by induction. At \(j=n\) both boundary equalities hold and \(p_3=q\), so condition~\eqref{eq:product-accept} is false, and Lemma~\ref{lem:boundary} excludes every other boundary tuple. Both schedules therefore return \(((u_n,v_n,z_n),z_1\cdots z_n)\) for every \(s_0\) and every \(n\geq0\). For instance, starting at \((0,0,0)\), the input \(1011\) produces the intermediate words \(1101\) and \(1001\) and the output \(1110\); the boundary states are \((1,0,0)\) and \((1,1,0)\), and both schedules finish at \((1,1,0)\).

The argument applies to any pipeline whose stages use disjoint components of the state. If \(S=S_1\times\cdots\times S_r\) and stage \(i\) computes its output and its new component from a table \(S_i\times A_{i-1}\to S_i\times A_i\), leaving the other components unchanged, then both schedules feed the same input prefix to each local table, and the pipeline is uniformly safe. This is the usual independence condition on effects. It is sufficient but not necessary: two copies of the reset stage \(R\) of Section~\ref{sec:witness} write the same state and still fuse.

\subsection{One automaton per schedule}
\label{sec:graph-automata}

For a fixed tuple \(b\) the registers take at most \(2m^{r+1}\) values, so a shortest counterexample consistent with \(b\) has length less than \(2m^{r+1}\). Splitting the register machine into one machine for each schedule improves this bound to \(2m^r-1\). Let \(E_b\) be the deterministic letter-to-letter transducer whose control state is the tuple \((p_1,\ldots,p_r)\), initially \((s_0,b_1,\ldots,b_{r-1})\), which it updates by the first line of~\eqref{eq:product-step} while it emits \(a_r\). At the end of the input it accepts exactly when \(p_i=b_i\) for all \(i<r\), and then outputs the final state \(p_r\).

Let \(F_b\) have control state \((p_1,\ldots,p_{r-1},q)\), initially \((s_0,b_1,\ldots,b_{r-2},s_0)\) when \(r\geq2\), and only \(q=s_0\) when \(r=1\). Its first \(r-1\) registers simulate the first \(r-1\) source traversals, and \(q\) runs \(h_P\). It emits the output of \(h_P\), accepts under the same equalities \(p_i=b_i\), and then outputs the final state \(q\). The two transducers accept the same inputs, and each has at most \(m^r\) control states.

Encode a word \(w=a_1\cdots a_n\), an output word \(v=c_1\cdots c_n\) and a final state \(s\) as
\begin{equation}
\operatorname{graph}(w,v,s)=(a_1,c_1)\cdots(a_n,c_n)\End_s,
\label{eq:graph-word}
\end{equation}
where the end symbols \(\End_s\) are fresh and distinct from the letters of \(A_0\times A_r\). The transducer \(E_b\) becomes a DFA for its graph words, which we call the graph DFA of \(E_b\), as follows. On a pair \((a,c)\), take the transition of \(E_b\) if its output is \(c\), and otherwise go to a rejecting sink. On \(\End_s\), go to a unique accepting terminal state if the boundary equalities \(p_i=b_i\) hold and the final state equals \(s\), and otherwise go to the sink. Every transition from the terminal state goes to the sink. The graph DFA of \(F_b\) is built in the same way. Because the two transducers have the same domain, their graph languages differ exactly when some word in that domain receives different returned pairs, that is, exactly when there is a counterexample consistent with \(b\).

\begin{lemma}[Distinguishing words]
\label{lem:dfa-bound}
In a DFA with \(N\) states, at least one of them accepting and at least one rejecting, any two states with different right languages are distinguished by a word of length at most \(N-2\).
\end{lemma}

\begin{proof}
Let \(\equiv_j\) identify states that agree on all words of length at most \(j\). The partition \(\equiv_0\) has at least two classes. If \(\equiv_{j+1}=\equiv_j\), the partition is stable under every transition and identifies exactly the states with equal right languages. Until this happens, each step adds at least one class, so at most \(N-2\) strict refinements occur, and \(\equiv_{N-2}\) already identifies exactly the states with equal right languages.
\end{proof}

\begin{theorem}[Counterexample length]
\label{thm:cutoff}
If an \(r\)-stage pipeline over \(m\) states is unsafe, it has a counterexample of length at most
\begin{equation}
B(m,r)=2m^r-1.
\label{eq:cutoff}
\end{equation}
The bound holds for a given initial state and for uniform safety.
\end{theorem}

\begin{proof}
Choose an initial state and the consistent boundary tuple of some counterexample. Take the disjoint union of the control states of the two graph DFAs, with one shared accepting terminal state and one shared rejecting sink. The resulting DFA has at most \(2m^r+2\) states, and its two initial states have different right languages, so Lemma~\ref{lem:dfa-bound} gives a distinguishing word of length at most \(2m^r\). Since one of the graph DFAs accepts this word, the word consists of pairs followed by one end symbol. Removing the end symbol and projecting the pairs to their first components gives a counterexample of length at most \(2m^r-1\). For uniform safety, a failure supplies a particular initial state to which the same argument applies.
\end{proof}

Enumerating all lists up to the bound takes time exponential in the bound. The register graph supports a direct search instead, which also returns a shortest counterexample.

\begin{proposition}[Shortest counterexamples]
\label{prop:bfs}
Consider the graph whose vertices are the register values \((b,p_1,\ldots,p_r,q,d)\) and whose edges are the updates~\eqref{eq:product-step}. Breadth-first search from the start vertices~\eqref{eq:registers}, for the given initial state or, for uniform safety, for every initial state, either reaches a vertex that satisfies~\eqref{eq:product-accept}, and then the letters on the path to it form a shortest counterexample, or proves the pipeline safe. The search visits at most \(2m^{2r}\) vertices and performs \(O(r\,|A_0|\,m^{2r})\) table lookups.
\end{proposition}

\begin{proof}
The vertex records \(b\in S^{r-1}\), \(r\) stage registers, \(q\) and \(d\), so there are at most \(m^{r-1}\cdot m^r\cdot m\cdot2=2m^{2r}\) vertices. Each vertex has \(|A_0|\) outgoing edges, and each edge costs \(r+1\) table lookups. A path from a start vertex to an accepting vertex spells a word that the construction accepts with the tuple \(b\) stored in the vertices, so by Lemma~\ref{lem:boundary} the words spelled by such paths are exactly the counterexamples. Breadth-first search returns a path of minimal length.
\end{proof}

For the pipeline \(R(TR)^t\) of Section~\ref{sec:witness}, this search returns the word \(a^{2^t}\). The factor \(m^{r-1}\) for the guessed boundaries makes the search exponential in the number of stages, and Section~\ref{sec:binary} shows that this cannot be avoided unless \(\mathsf{P}=\PSPACE\).

\subsection{A fixed number of stages}

\begin{theorem}
\label{thm:nl}
For every fixed \(r\geq2\), safety at a given initial state is \(\NL\)-complete. Uniform safety is in \(\NL\) for every fixed \(r\) and is \(\NL\)-complete for every fixed \(r\geq3\). A single stage is always safe.
\end{theorem}

\begin{proof}
A single stage is safe because \(\E_P=\widehat f_1=\F_P\). For membership, a nondeterministic algorithm for unsafety guesses the boundary states and then guesses the input one letter at a time while it maintains the registers~\eqref{eq:registers}. A counter bounds the length by \(2m^r-1\), and at a guessed end of the input the algorithm tests~\eqref{eq:product-accept}. The boundary tuple, the registers and the counter use \(O(r\log(m+1))\) bits, and the current letter and the indices used to scan the tables use logarithmic space in the input. For fixed \(r\) this is a nondeterministic logspace procedure, also when the initial state is guessed. Since \(\NL=\mathsf{coNL}\)~\citep{Immerman1988}, safety is in \(\NL\).

For hardness with two stages, we reduce from nonemptiness of DFAs, which is \(\NL\)-complete because reachability in directed graphs is \(\NL\)-complete~\citep{Jones1975}. Take a complete DFA \(D=(Q,\Sigma,\delta,q_0,A)\) whose initial state is not accepting; prefixing a fresh letter to every accepted word achieves this without changing nonemptiness. Let the first stage \(T_D\) have state set \(Q\), simulate \(D\) on letters of \(\Sigma\), and emit each letter unchanged. On a delimiter \(\#\), \(T_D\) emits \(\#_1\) if the current state is accepting and \(\#_0\) otherwise, and resets to \(q_0\). Let the second stage \(R_D\) emit its input letter unchanged and reset the state to \(q_0\).

Starting at \(q_0\), the source traversal by \(T_D\) marks a delimiter with \(\#_1\) exactly when the segment before it belongs to \(L(D)\), and the subsequent traversal by \(R_D\) keeps these marks. In the target schedule, \(R_D\) resets the state after every letter, so \(T_D\) processes every delimiter at the nonaccepting state \(q_0\) and emits \(\#_0\). All other letters agree, and both schedules end at \(q_0\) on nonempty lists. The pipeline \(T_DR_D\) is therefore unsafe exactly when \(D\) accepts some word. This proves hardness of unsafety, and closure of \(\NL\) under complement gives hardness of safety. Appending identity stages gives the same result for every larger fixed \(r\).

For uniform safety, prepend a reset stage on the input alphabet. On every nonempty list, the source traversal by \(T_D\) then starts at \(q_0\), and so does every step of \(T_D\) in the target schedule; empty lists agree for every initial state. This gives hardness for three stages, and identity stages extend it to every fixed \(r\geq3\).
\end{proof}

Theorem~\ref{thm:cutoff}, Proposition~\ref{prop:bfs} and Theorem~\ref{thm:nl} together prove Theorem~\ref{thm:main}(a).

\section{Singleton elements}
\label{sec:singleton}

When all element types are singletons, the list carries no information between stages. A stage becomes a total transformation \(F_i:S\to S\), and only the list length \(n\) matters. Write
\begin{equation}
E_P(n)=F_r^n\circ\cdots\circ F_1^n,
\qquad
G_P=F_r\circ\cdots\circ F_1.
\label{eq:unary-semantics}
\end{equation}
Fusion is safe exactly when \(E_P(n)=G_P^n\) for every \(n\), where the equality is evaluated at the given state or at every state.

\begin{lemma}[A length bound independent of the number of stages]
\label{lem:periodicity}
Put \(L_m=\operatorname{lcm}(1,\ldots,m)\). A pipeline with singleton elements is safe if and only if it is safe at every length \(n\) with
\begin{equation}
0\leq n\leq m+L_m-2.
\label{eq:unary-bound}
\end{equation}
The criterion holds for every number of stages and for both conventions on the initial state.
\end{lemma}

\begin{proof}
For any transformation \(F:S\to S\), every orbit enters a cycle after at most \(m-1\) steps, and every cycle length is at most \(m\) and therefore divides \(L_m\). Hence
\begin{equation}
F^{n+L_m}=F^n\qquad(n\geq m-1).
\label{eq:transformation-period}
\end{equation}
Equation~\eqref{eq:transformation-period} applies to each \(F_i\) and to \(G_P\), so both sides of the fusion equality are periodic with period \(L_m\) from \(n=m-1\) onwards. The range~\eqref{eq:unary-bound} contains this initial segment and one complete period. For \(m=1\) the range contains only \(n=0\), and every transformation is the identity.
\end{proof}

\begin{theorem}[Singleton elements]
\label{thm:conp}
Safety of pipelines with singleton elements is \(\coNP\)-complete, both for explicit sequences and for acyclic straight-line descriptions, and both at a given initial state and uniformly.
\end{theorem}

\begin{proof}
For membership, it suffices to consider straight-line grammars, because an explicit sequence of \(r\) stages has a grammar with \(O(r)\) productions. A grammar whose start variable expands to the empty sequence is safe. Otherwise a certificate of unsafety consists of an initial state, if needed, and a length \(n\) in the range~\eqref{eq:unary-bound}, written in binary. Since \(L_m\) divides \(m!\), the length has \(O(m\log m)\) bits.

To check the certificate, compute two transformation tables for each variable \(X\): \(E_X(n)\), the composition of the \(n\)-th powers of its stages, and \(G_X\), the composition of the stages themselves. A stage \(f\) on a right-hand side has the tables \(F_f^n\), computed by repeated squaring, and \(F_f\); an empty variable has two identity tables. A concatenation \(X=YZ\) uses
\begin{equation}
E_X(n)=E_Z(n)\circ E_Y(n),
\qquad
G_X=G_Z\circ G_Y.
\label{eq:unary-slp}
\end{equation}
At the start variable, compare \(E_X(n)(s)\) with \(G_X^n(s)\), where \(G_X^n\) is again computed by repeated squaring. Each table has \(m\) entries, so the check takes time polynomial in the grammar, the tables and \(\log n\), and it never expands the sequence of stages. Unsafety is therefore in \(\NP\) in both representations.

For hardness, we reduce from nonemptiness of the intersection of unary DFAs. This problem is \(\NP\)-complete: \citet[Section~6]{StockmeyerMeyer1973} reduce satisfiability to inequivalence of regular expressions over a one-letter alphabet, and \citet[Theorem~4.1]{Fernau2021} state the result for unary DFAs. Let \(D_i=(Q_i,\{a\},\delta_i,q_i^0,A_i)\), for \(1\leq i\leq k\), be the automata. Replacing each language \(L(D_i)\) by \(a^2L(D_i)\), using two new nonaccepting states, preserves nonemptiness of the intersection, and afterwards every automaton rejects the lengths \(0\) and \(1\). We use the modified automata below.

Define the state set
\begin{equation}
S=\{\seed,\good,\bad\}\ \sqcup\
\bigsqcup_{i=1}^k\bigl(\{i\}\times Q_i\times\{0,1\}\bigr).
\label{eq:unary-reduction-state}
\end{equation}
The bit records whether all acceptance tests completed so far have succeeded. Let \(R\) send every state to \(\seed\). The first stage is
\begin{equation}
F_1(s)=
\begin{cases}
(1,\delta_1(q),b),&s=(1,q,b),\\
(1,\delta_1(q_1^0),1),&\text{otherwise},
\end{cases}
\label{eq:first-unary-stage}
\end{equation}
and for \(i>1\) the stage \(F_i\) is the total transformation
\begin{equation}
F_i(s)=
\begin{cases}
(i,\delta_i(q),b),&s=(i,q,b),\\
(i,\delta_i(q_i^0),b\land[q\in A_{i-1}]),&s=(i-1,q,b),\\
(i,\delta_i(q_i^0),0),&\text{otherwise}.
\end{cases}
\label{eq:other-unary-stage}
\end{equation}
Finally, let \(H\) fix \(\good\) and \(\bad\), send \((k,q,b)\) to \(\good\) exactly when \(b=1\) and \(q\in A_k\), and send all other states to \(\bad\). The transformation \(H\) is idempotent.

Consider \(P=R\,F_1\cdots F_k\,H\). At length zero both schedules are the identity. At every positive length \(n\), the source traversal of \(R\) resets the state to \(\seed\), and induction over \(i\) shows that after \(F_i^n\) the state is
\begin{equation}
\left(i,\delta_i^n(q_i^0),\
\bigwedge_{j<i}[\delta_j^n(q_j^0)\in A_j]\right),
\label{eq:unary-reduction-invariant}
\end{equation}
where an empty conjunction is true. The first application of \(F_i\) records whether the preceding automaton accepts and performs the first transition of the current automaton; the remaining \(n-1\) applications advance only the current automaton. Since \(H^n=H\), the source schedule ends at \(\good\) exactly when every automaton accepts \(a^n\).

In the target schedule, \(H\circ F_k\circ\cdots\circ F_1\circ R\) is the constant map to \(\bad\): each automaton advances once, and the rejection of length one by the first automaton makes the conjunction false, or is tested directly by \(H\) when \(k=1\). Every positive-length target traversal therefore ends at \(\bad\), and the pipeline is unsafe exactly when the automata accept a common word. The reset \(R\) makes this equivalence independent of the initial state. The construction has polynomially many states and table entries, which proves the lower bound for explicit sequences and hence for straight-line descriptions.
\end{proof}

For example, let \(D_1\) accept the words of odd length and \(D_2\) the words whose length is congruent to \(2\) modulo \(3\), with two and three states. After the shift by \(a^2\) the automata have four and five states, the state set~\eqref{eq:unary-reduction-state} has \(21\) elements, and the least length accepted by both automata is \(7\). The pipeline \(RF_1F_2H\) is safe at every length up to \(6\), and at length \(7\) the source schedule ends at \(\good\) while the target schedule ends at \(\bad\).

\begin{corollary}[Fixed state set]
\label{cor:fixed-unary}
For each fixed finite state set, safety with singleton elements is decidable in time linear in an explicit sequence of stages or in a straight-line description, with a constant that depends on the state set.
\end{corollary}

\begin{proof}
For fixed \(m\), the set of lengths in~\eqref{eq:unary-bound} is fixed. For each of these lengths, evaluate the two transformation tables at every production using~\eqref{eq:unary-slp}. The number and size of the tables are constant, so a grammar with \(p\) productions needs \(O(p)\) word-RAM operations after parsing and topological ordering. An explicit sequence is a special case.
\end{proof}

Theorem~\ref{thm:conp} and Corollary~\ref{cor:fixed-unary} prove Theorem~\ref{thm:main}(b). For a fixed state set, the table \(G_P\) and the finitely many tables \(E_P(n)\) with \(n\) in~\eqref{eq:unary-bound} summarise a pipeline, and concatenation of pipelines composes these summaries. With binary elements a fixed state set does not make the problem easy: the next section shows that it becomes \(\PSPACE\)-complete.

\section{Binary elements and a fixed library of stages}
\label{sec:binary}

For arbitrary finite element types, the procedure of Section~\ref{sec:criterion} uses nondeterministic polynomial space in the size of an explicit pipeline, because the boundary tuple, the registers and the length counter have polynomial size. By Savitch's theorem~\citep{Savitch1970}, nondeterministic polynomial space equals \(\PSPACE\), which is closed under complement, so both safety problems belong to \(\PSPACE\).

For the matching lower bound with a fixed library, we embed the word functions of a fixed invertible Mealy automaton. The hardness comes from the following result on automaton groups.

\begin{proposition}[{\citet[Corollary~29]{WaechterWeiss2023}}]
\label{prop:external-group}
There is an invertible Mealy automaton over a binary alphabet whose group has a \(\PSPACE\)-complete word problem and an \(\EXPSPACE\)-complete word problem for sequences of generators given by straight-line programs.
\end{proposition}

The word problem asks whether a sequence of generators and inverse generators acts as the identity on every finite binary word. We include the inverse states in the automaton and write its state set as \(Q^{\pm}\), with transition and output functions
\begin{equation}
\delta:Q^{\pm}\times\{0,1\}\longrightarrow Q^{\pm},
\qquad
\lambda:Q^{\pm}\times\{0,1\}\longrightarrow\{0,1\}.
\label{eq:group-machine}
\end{equation}
We write \(g(w)\) for the word function of the automaton started at state \(g\). The construction below uses the binary element type for every stage.

\subsection{A lifting that fixes every one-letter word}

Taking the automaton states themselves as stages does not work, because in the target schedule these stages still compute a nontrivial function, so the two schedules would differ even when the group word is trivial. The lifting below makes each stage act as the identity on single letters while it keeps the action of the group on longer words.

Let \(S=\{\idle\}\sqcup Q^{\pm}\). The reset stage \(R\) emits its input bit and sets the state to \(\idle\). For each generator or inverse generator \(g\), the stage \(H_g\) is defined by
\begin{equation}
\begin{aligned}
R(s,a)&=(\idle,a),\\
H_g(\idle,0)&=(\idle,0),\\
H_g(\idle,1)&=(g,1),\\
H_g(q,a)&=(\delta(q,a),\lambda(q,a))\qquad(q\in Q^{\pm}).
\end{aligned}
\label{eq:group-lift}
\end{equation}
The set \(S\), the element type and this library are fixed and do not depend on a sequence of generators.

\begin{lemma}[Prefix lifting]
\label{lem:lift}
Let \(\widetilde g\) map each binary word to the output word of a traversal of \(H_g\) started at \(\idle\). Then
\begin{equation}
\widetilde g(0^j)=0^j,
\qquad
\widetilde g(0^j1w)=0^j1g(w).
\label{eq:prefix-lift}
\end{equation}
The lifting preserves composition and is injective on word functions.
\end{lemma}

\begin{proof}
A leading zero leaves the machine at \(\idle\) and is emitted unchanged. The first one is also emitted unchanged and moves the machine to state \(g\), after which every bit follows the original automaton; this proves~\eqref{eq:prefix-lift}. Every lifted function preserves the prefix that consists of the leading zeros and the first one, so successive lifted functions apply the corresponding original functions to the same suffix, and composition is preserved. Restricting a lifted function to words \(1w\) recovers \(g(w)\), so different word functions have different lifts.
\end{proof}

For instance, if \(g\) complements every bit, then \(\widetilde g(00101)=00110\): the prefix \(001\) is copied and the suffix \(01\) is complemented.

\begin{theorem}[A fixed library with a $\PSPACE$-complete safety problem]
\label{thm:pspace}
There is a fixed finite state set and a fixed finite library of stages over a binary element type for which safety of explicit sequences of stages is \(\PSPACE\)-complete. This holds at a given initial state and uniformly, and also when the final state is hidden and only the returned word is observed.
\end{theorem}

\begin{proof}
Given a sequence \(g_1,\ldots,g_t\) of generators of the group in Proposition~\ref{prop:external-group}, form the pipeline
\begin{equation}
P=R\,H_{g_1}\,R\,H_{g_2}\,R\,\cdots\,H_{g_t}\,R.
\label{eq:hard-pipeline}
\end{equation}
On a nonempty word, the source schedule starts every traversal of \(H_{g_i}\) at \(\idle\), so it returns \((\widetilde g_t\circ\cdots\circ\widetilde g_1)(w)\) on an input \(w\), and the final traversal of \(R\) ends at \(\idle\). By Lemma~\ref{lem:lift}, the map \(\widetilde g_t\circ\cdots\circ\widetilde g_1\) is the identity exactly when \(g_t\circ\cdots\circ g_1\) is the identity. Here \(g_1\) acts first; for the opposite convention, reverse the sequence.

In the target schedule, every \(H_{g_i}\) is immediately preceded by \(R\). It therefore receives state \(\idle\) at every list position, emits its input bit unchanged, and is followed by a reset. The target output is the input word, and its final state on a nonempty list is \(\idle\). On the empty list both schedules keep the supplied initial state. The reduction thus introduces no difference in the final state, for any initial state.

Hence~\eqref{eq:hard-pipeline} is safe exactly when the group word is the identity. The pipeline has linear length and uses only the fixed library~\eqref{eq:group-lift}, so Proposition~\ref{prop:external-group} gives \(\PSPACE\)-hardness. Membership follows from the procedure of Section~\ref{sec:criterion}. Hiding the final state removes the last disjunct of~\eqref{eq:product-accept}, which keeps the upper bound, and the same reduction proves hardness.
\end{proof}

\subsection{Acyclic sharing}

\begin{theorem}[Pipelines with sharing]
\label{thm:expspace}
For the library of Theorem~\ref{thm:pspace}, safety of sequences of stages described by acyclic straight-line grammars is \(\EXPSPACE\)-complete, for both conventions on the initial state and with the final state visible or hidden.
\end{theorem}

\begin{proof}
A grammar of size \(n\) expands to a sequence of \(2^{O(n)}\) stages. Running the nondeterministic procedure on the expanded sequence needs exponential space for the registers, and the stage at each position can be read off the grammar without expanding it. Savitch's simulation squares the space bound, which remains exponential.

For hardness, take a straight-line program over the generators of Proposition~\ref{prop:external-group}. Replace each terminal \(g\) by \(H_gR\), keep the concatenation productions, and prepend one \(R\) to the start variable. The size grows linearly, and the expansion is exactly~\eqref{eq:hard-pipeline}. The proof of Theorem~\ref{thm:pspace} makes its safety equivalent to the triviality of the compressed group word, and Proposition~\ref{prop:external-group} gives \(\EXPSPACE\)-hardness.
\end{proof}

Theorems~\ref{thm:pspace} and~\ref{thm:expspace} prove Theorem~\ref{thm:main}(c). Together with Theorem~\ref{thm:conp} they show that sharing has opposite effects for singleton and for binary elements. With singleton elements, the behaviour of a fragment at each relevant length is a table on \(S\), and the grammar composes these tables directly. With binary elements, the intermediate lists carry information from one traversal to the next, and a fixed set of stages can encode the compressed word problem.

\section{Exact long counterexamples with two states}
\label{sec:witness}

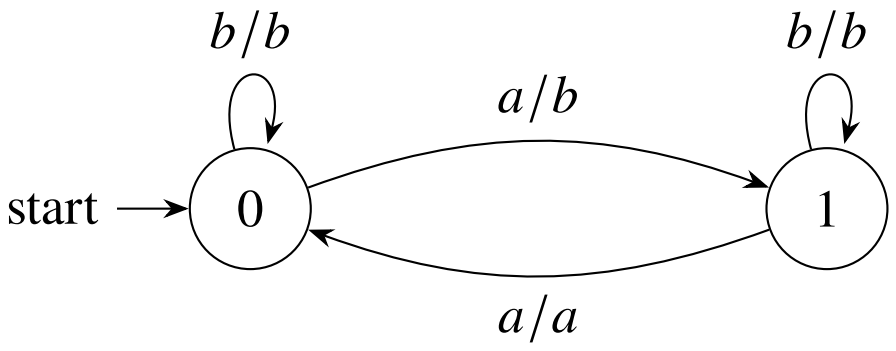
\begin{figure}[t]
\centering
\begin{tikzpicture}[>=Stealth,node distance=3.0cm,auto,every state/.style={minimum size=8mm}]
\node[state,initial] (z) {$0$};
\node[state] (o) [right=of z] {$1$};
\path[->]
  (z) edge[bend left=20] node {$a/b$} (o)
  (o) edge[bend left=20] node {$a/a$} (z)
  (z) edge[loop above] node {$b/b$} (z)
  (o) edge[loop above] node {$b/b$} (o);
\end{tikzpicture}
\caption{The two-state stage \(T\); an edge label gives input/output. In the pipelines \(R(TR)^t\) every traversal of \(T\) starts at \(0\) because a reset precedes it. The automaton is the dual of the adding machine used by \citet[Proposition~4]{DAngeli2017}.}
\label{fig:decimation}
\Description{A two-state automaton: on a, state 0 goes to 1 emitting b, state 1 goes to 0 emitting a; b loops on both states.}
\end{figure}

Long counterexamples occur already for a library much smaller than the one used for hardness. We adapt the two-state automaton of \citet[Proposition~4]{DAngeli2017}. Let \(S=\{0,1\}\), let the element type be \(\{a,b\}\), and define
\begin{equation}
\begin{aligned}
R(s,x)&=(0,x),\\
T(0,a)&=(1,b),&
T(1,a)&=(0,a),&
T(s,b)&=(s,b).
\end{aligned}
\label{eq:decimation}
\end{equation}
In Haskell, with the element type \texttt{data AB = A | B} and the state \texttt{False} for \(0\),
\begin{verbatim}
t :: AB -> State Bool AB
t A = do { s <- get; put (not s); return (if s then A else B) }
t B = return B
\end{verbatim}
and \(R\) is \verb|\x -> put False >> return x|. Figure~\ref{fig:decimation} shows \(T\). A traversal of \(T\) started at state \(0\) keeps every second occurrence of \(a\) and turns the others into \(b\); a \(b\) is emitted unchanged and does not change the state.

\begin{theorem}[Exponential length]
\label{thm:long}
For \(t\geq1\), the pipeline \(P_t=R(TR)^t\) has \(2t+1\) stages, and its shortest counterexample has length exactly \(2^t\). This holds at every initial state, with the final state visible or hidden.
\end{theorem}

\begin{proof}
Number the occurrences of \(a\) in the input from one. One traversal of \(T\) from \(0\) turns the odd-numbered occurrences into \(b\) and keeps the even-numbered ones. Since \(b\) does not affect the state, a second traversal after a reset keeps exactly the original occurrences whose numbers are multiples of four. By induction, after \(t\) traversals an \(a\) survives exactly when its original number is divisible by \(2^t\).

In the target schedule of \(R(TR)^t\), the first \(T\) receives state \(0\) at every position, so it turns \(a\) into \(b\), and every later \(T\) leaves that \(b\) unchanged; an original \(b\) also stays unchanged. The target output is therefore \(b^{|w|}\). A word shorter than \(2^t\) has fewer than \(2^t\) occurrences of \(a\), so its source output is also \(b^{|w|}\). On \(a^{2^t}\), the last \(a\) survives the source schedule and the outputs differ.

The final reset makes both schedules end at \(0\) on every nonempty input, and both keep the initial state on the empty input. The shortest counterexample therefore has exactly the stated length, for every initial state and whether or not the final state is observed.
\end{proof}

For example, \(R(TR)^3\) gives equal results under both schedules on every list of length at most seven, while on \(a^8\) the source schedule returns \(b^7a\) and the target schedule returns \(b^8\). On \(R(TR)^7\) every list of length at most \(127\) passes, so a property-based test that draws lists of length at most \(100\) cannot detect the error.

\begin{corollary}[Doubly exponential length]
\label{cor:double}
An acyclic grammar of size \(O(n)\) over the two stages~\eqref{eq:decimation} describes a pipeline whose shortest counterexample has length exactly \(2^{2^n}\).
\end{corollary}

\begin{proof}
Use the productions
\begin{equation}
X_0=TR,\qquad X_{j+1}=X_jX_j\ (0\leq j<n),
\qquad P=RX_n.
\label{eq:counter-grammar}
\end{equation}
The expansion of \(P\) contains \(2^n\) copies of \(TR\), and Theorem~\ref{thm:long} with \(t=2^n\) applies.
\end{proof}

Theorem~\ref{thm:long} and Corollary~\ref{cor:double} prove Theorem~\ref{thm:obstructions}(a). For a fixed state set, Theorem~\ref{thm:cutoff} bounds the length of counterexamples exponentially in the number of stages, and Theorem~\ref{thm:long} shows that this growth occurs already for the two stages \(R\) and \(T\). Under sharing the upper bound becomes doubly exponential in the size of the description, and Corollary~\ref{cor:double} attains it.

\section{Commutation, pairs and streaming}
\label{sec:obstructions}

\subsection{Commuting bodies need not fuse}
\label{sec:commuting}

\citet[Section~5.4]{GibbonsOliveira2009} conjecture that the fusion law \(\mathsf{traverse}\,f\bullet\mathsf{traverse}\,g=\mathsf{traverse}\,(f\bullet g)\) holds in every monad, provided that the Kleisli arrows commute, \(f\bullet g=g\bullet f\). \citet[Appendix~A.2]{GibbonsBird2012} refute the conjecture with two arrows that undo each other, \(f\bullet g=g\bullet f=\mathsf{return}\), over a state that holds a stream of labels. On a pair, the two traversals return the original pair but swap the first two labels of the stream, whereas a traversal with \(\mathsf{return}\) leaves the stream unchanged. In the model of Section~\ref{sec:model}, Kleisli composition is composition of tables, so the conjecture asserts that a two-stage pipeline is uniformly safe whenever its stages commute. For singleton elements this is true: if \(F_1\circ F_2=F_2\circ F_1\), then \(F_2^n\circ F_1^n=(F_2\circ F_1)^n\) for every \(n\). With two letters it fails, and the stage \(T\) of Section~\ref{sec:witness} gives a counterexample of the smallest possible size.

\begin{proposition}[A self-commuting stage that does not fuse]
\label{prop:conjecture}
Let \(T\) be the stage in~\eqref{eq:decimation}. The pair \(f=g=T\) satisfies the premise of the conjecture, but the pipeline \(TT\) is unsafe at both initial states:
\begin{equation}
\begin{aligned}
\E_{TT}(0,aaa)&=(0,bab)\ne(1,bbb)=\F_{TT}(0,aaa),\\
\E_{TT}(1,aa)&=(0,ab)\ne(1,bb)=\F_{TT}(1,aa).
\end{aligned}
\label{eq:conjecture-failure}
\end{equation}
The returned words differ, so the failure persists when the final state is hidden. Every unsafe pipeline of two commuting stages has at least two states and at least two letters, and each of its counterexamples has length at least two; the counterexample \(aa\) at state \(1\) attains all three bounds.
\end{proposition}

\begin{proof}
The composite \(T\circ T\) maps \((s,a)\) to \((1,b)\) for both \(s\) and fixes \((s,b)\), so the target schedule returns \(b\) at every position and is at state \(1\) after the first position. In the source schedule from state \(0\), the first traversal maps \(aaa\) to \(bab\) and ends at \(1\), and the second traversal maps \(bab\) to itself and ends at \(0\). From state \(1\), the first traversal maps \(aa\) to \(ab\) and ends at \(1\), and the second maps \(ab\) to itself and ends at \(0\).

For the lower bounds, a stage over one state is a function on letters, and both schedules apply the composite function at every position. Over one letter, commuting stages are uniformly safe by the identity stated before the proposition. On the empty list both schedules return the initial state, and on a list of length one both compute \(h_P\) at the single position.
\end{proof}

Commutation is the wrong premise because it compares the two orders of \(f\) and \(g\) on one element, whereas the source schedule lets the first stage process the whole list before the second stage starts. The first traversal of \(T\) passes its final state, the parity of the number of occurrences of \(a\), to the second traversal, and no condition on single elements constrains this state. An exhaustive run of the search of Proposition~\ref{prop:bfs} shows that \(T\) is typical, and that commutation is neither sufficient nor necessary for fusion.

\begin{proposition}[Stages over two states and two letters]
\label{prop:census}
Let \(S=\{0,1\}\) and let every element type be \(\{a,b\}\), so that there are \(4^4=256\) stages. Every stage commutes with itself, but \(156\) of them are not uniformly safe when fused with themselves, and \(138\) are unsafe at state \(0\). Of the \(65{,}536\) ordered pairs of stages, \(2{,}824\) commute, and \(860\) of these are not uniformly safe. Conversely, \(11{,}576\) pairs are uniformly safe, and \(9{,}612\) of them do not commute. Every pair that is not uniformly safe has a counterexample of length two.
\end{proposition}

\begin{proof}
Enumerate the stages and run the search of Proposition~\ref{prop:bfs} on every pair, once with both initial states and once with the initial state \(0\). The search is exact by Lemma~\ref{lem:boundary}, so the counts are the numbers of pairs with the stated properties. Commutation is checked by comparing the two composite tables.
\end{proof}

\subsection{Pairwise safety does not compose}

A natural way to validate a long pipeline is to check every pair of its stages. For the premise of the general fusion law~\citep{GibbonsOliveira2009} this suffices, because commutativity of the monad holds for all computations at once. For safety itself it does not suffice, even with singleton elements. Our example uses idempotent stages, for which safety reduces to a property of one composite map.

\begin{lemma}[Idempotent stages]
\label{lem:idempotent}
Let \(F_1,\ldots,F_r\) be idempotent transformations of \(S\), viewed as stages with singleton elements. The pipeline \(F_1\cdots F_r\) is uniformly safe if and only if its composite \(G=F_r\circ\cdots\circ F_1\) is idempotent.
\end{lemma}

\begin{proof}
For \(n\geq1\) idempotence gives \(F_i^n=F_i\), so the source schedule at length \(n\) is \(E(n)=G\), whereas the target schedule is \(G^n\). At \(n=0\) both are the identity. Hence the pipeline is uniformly safe if and only if \(G^n=G\) for every \(n\geq1\), which holds if and only if \(G^2=G\).
\end{proof}

\begin{theorem}[Pairwise safety]
\label{thm:pairwise}
Let \(S=\{0,1,2,3\}\) and define the idempotent transformations
\begin{equation}
A=(0,0,0,3),\qquad B=(1,1,2,3),\qquad C=(2,1,2,2),
\label{eq:four-state}
\end{equation}
where the tuple lists the images of \(0,1,2,3\). Every ordered pair of \(A\), \(B\) and \(C\) is uniformly safe, but the pipeline \(ABC\) is unsafe at state \(3\) on the list of length two.
\end{theorem}

\begin{proof}
By Lemma~\ref{lem:idempotent} it suffices to compute composites. A pair of equal stages has an idempotent composite. For the other ordered pairs, with the first stage applied first,
\begin{equation}
\begin{aligned}
B\circ A&=(1,1,1,3),& A\circ B&=(0,0,0,3),& C\circ A&=(2,2,2,2),\\
A\circ C&=(0,0,0,0),& C\circ B&=(1,1,2,2),& B\circ C&=(2,1,2,2),
\end{aligned}
\label{eq:four-state-pairs}
\end{equation}
and each of these maps is idempotent. The composite of all three stages is \(G=C\circ B\circ A=(1,1,1,2)\), and \(G^2(3)=G(2)=1\ne2=G(3)\). At length two the source schedule is \(G\) and the target schedule is \(G^2\), so the final states from state \(3\) differ.
\end{proof}

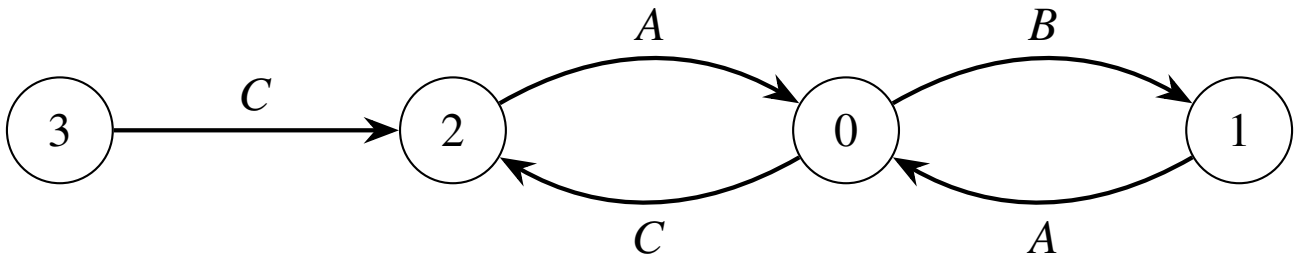
\begin{figure}[t]
\centering
\begin{tikzpicture}[>=Stealth,every node/.style={font=\small},st/.style={circle,draw,minimum size=7mm}]
\node[st] (s3) at (0,0) {$3$};
\node[st] (s2) at (2.6,0) {$2$};
\node[st] (s0) at (5.2,0) {$0$};
\node[st] (s1) at (7.8,0) {$1$};
\draw[->,thick] (s3) -- node[above] {$C$} (s2);
\draw[->,thick] (s2) to[bend left=30] node[above] {$A$} (s0);
\draw[->,thick] (s0) to[bend left=30] node[below] {$C$} (s2);
\draw[->,thick] (s0) to[bend left=30] node[above] {$B$} (s1);
\draw[->,thick] (s1) to[bend left=30] node[below] {$A$} (s0);
\end{tikzpicture}
\caption{The moves of the stages in~\eqref{eq:four-state} that change the state; every other state is fixed. One run of \(A\), \(B\), \(C\) takes \(3\) to \(2\), and a second run takes \(2\) through \(0\) to \(1\). Every pair of stages reaches its fixed point after one run.}
\label{fig:four-state}
\Description{Four states in a row, 3, 2, 0, 1, with arrows labelled by the stage that performs each move.}
\end{figure}

Figure~\ref{fig:four-state} explains the example. Starting at \(3\), the stages \(A\) and \(B\) do nothing and \(C\) moves to \(2\); only in a second round can \(A\) and \(B\) act on \(2\). The source schedule, which runs each idempotent stage as a block, performs one round, whereas the target schedule on a list of length two performs two. With singleton elements the example is the smallest of its kind, and binary elements make the state set smaller still.

\begin{proposition}[Small pairwise obstructions]
\label{prop:pairwise-census}
Call an ordered triple of stages a pairwise obstruction if every ordered pair of its stages, including each stage paired with itself, is uniformly safe, while the pipeline of the three stages is not. With singleton elements there is no pairwise obstruction over at most three states, and there are \(3{,}240\) over four states. Over two states with the element type \(\{a,b\}\) there are \(1{,}820\).
\end{proposition}

\begin{proof}
For singleton elements, enumerate all transformations of a set with at most four elements and decide uniform safety of every pair and every triple with Lemma~\ref{lem:periodicity}. For two states and two letters, enumerate the \(256\) stages and use the search of Proposition~\ref{prop:bfs}.
\end{proof}

Theorem~\ref{thm:pairwise} and Propositions~\ref{prop:conjecture}, \ref{prop:census} and~\ref{prop:pairwise-census} prove Theorem~\ref{thm:obstructions}(b) and (c). For singleton elements, pairwise commutation of the \(F_i\) would suffice for safety, because the factors of \(F_r^n\circ\cdots\circ F_1^n\) could then be rearranged into \(n\) copies of \(G_P\). Theorem~\ref{thm:pairwise} shows that a successful pairwise safety check does not establish this premise, and Proposition~\ref{prop:conjecture} shows that with two letters the premise itself no longer suffices.

\subsection{Some two-stage pipelines have no bounded one-pass implementation}

When the target schedule is unsafe, a compiler could look for a different one-pass program that computes the source function. For the stages \texttt{parity} and \texttt{flipIfOdd} of the introduction, every such program needs storage that grows with the length of the list. As tables over \(S=\{0,1\}\) and the element type \(\{0,1\}\) they are
\begin{equation}
f(s,a)=(s\mathbin{\oplus}a,a),
\qquad
g(s,a)=(s,s\mathbin{\oplus}a).
\label{eq:parity-stages}
\end{equation}
Starting at state \(0\), the source schedule of \(fg\) computes the parity \(p(w)\) and then complements every bit exactly when that parity is one:
\begin{equation}
\E_{fg}(0,w)=
\left(p(w),\,w\mathbin{\oplus}p(w)^{|w|}\right),
\qquad
p(w)=\bigoplus_{i=1}^{|w|}w_i,
\label{eq:parity-function}
\end{equation}
where \(p(w)^{|w|}\) is the constant word of length \(|w|\) and the exclusive-or of words is taken position by position.

\begin{proposition}[Streaming storage]
\label{prop:stream-space}
Consider deterministic one-pass programs that read each input position once and emit output irrevocably in order. Every such program that computes the output word of~\eqref{eq:parity-function} on all inputs of length \(n\geq2\) needs at least \(2^{n-2}\) distinct internal configurations, even if \(n\) is known in advance. In particular, no program with a fixed finite set of configurations computes it for all lengths.
\end{proposition}

\begin{proof}
Before the last input bit is read, the two possible values of that bit lead to opposite parities and hence to opposite first output bits, so the program has emitted nothing after reading a prefix of length \(n-1\). Consider the \(2^{n-2}\) prefixes of length \(n-1\) that start with zero, and suppose two of them, \(x\neq y\), lead to the same configuration. Appending the bit zero to both then yields the same output. Each output is either the input or its complement, so equal outputs force \(x0\) and \(y0\) to be equal or complementary, and the common first bit excludes the second case. Hence the \(2^{n-2}\) prefixes lead to distinct configurations. Storing the input and one parity bit achieves \(O(n)\) bits, so the storage requirement is linear in \(n\).
\end{proof}

Configurations include every writable location and the finite control. The bound relies on append-only output and a single read of each position; with a second pass over the input, a program can compute the parity first and then emit the output with one bit of storage.

\section{Related work}
\label{sec:related}

\paragraph{Deforestation and fusion laws}
Wadler's deforestation~\citep{Wadler1990}, short-cut fusion~\citep{Gill1993} and stream fusion~\citep{Coutts2007} eliminate intermediate structures in pure programs by applying laws that hold for every pure program of the required form. \citet[Section~3]{ManzinoPardo2008} analyse how the order of effects constrains fusion; their \(\mathsf{fold}/\mathsf{mbuild}\) law combines a monadic producer with a lifted pure fold. \citet{JohannGhani2009} quantify the producer over monadic algebras and define a monadic fold through a distributive law \(F(MA)\to M(FA)\). These laws justify fusion for all programs of a given shape. We instead fix finite \(\State\) stages and decide whether the particular change of schedule in~\eqref{eq:question} preserves the returned word and the final state.

\paragraph{Laws of traversals}
\citet{McBridePaterson2008} introduced applicative functors and traversable structures, which give the setting in which traversals are usually studied. \citet[Section~5.4]{GibbonsOliveira2009} prove that monadic traversals fuse when the monad is commutative, show with two state updates that the law fails otherwise, and conjecture that it holds whenever the bodies commute. \citet[Appendix~A.2]{GibbonsBird2012} refute this conjecture with two mutually inverse arrows over a stream of labels; Proposition~\ref{prop:conjecture} gives a counterexample that is minimal in the number of states, letters and positions, and Proposition~\ref{prop:census} shows that the conjecture fails for most small stages. \citet{Jaskelioff2012} propose laws that characterise traversals, prove that finitary containers satisfy them, and derive the fusion law for commutative monads from these laws~\citep[Lemma~4.1]{Jaskelioff2012}. \citet{Bird2013} prove a representation theorem for lawful traversals and use it to establish an inversion law for monadic traversals; they also note that the fusion law fails even when \(g\bullet f=\mathsf{return}\). \citet{GibbonsHinze2011} reason equationally about monadic programs through axioms of the effect operations, such as the four axioms that relate \(\mathsf{get}\) and \(\mathsf{put}\). These results give conditions that hold for all computations of a monad. For a non-commutative state, safety of fusion depends on the individual stages, and we determine the complexity of deciding it.

\paragraph{Loop fusion and commutativity analysis}
In optimising compilers for imperative languages, loop fusion is justified by dependence analysis~\citep{Kennedy1994}, and commutativity analysis~\citep{Rinard1997} checks whether operations on shared objects commute so that their order can be changed. Both are sound sufficient conditions. \citet{Imanishi2018} fuse dependent loops for verification: they guess the final state of a preceding loop, run renamed loop bodies together, and validate the guess afterwards, using nondeterminism and divergence on an inconsistent guess to preserve partial correctness. Section~\ref{sec:criterion} turns the same guess of boundary states into a decision procedure that compares two deterministic schedules exactly, including their returned lists and final states.

\paragraph{Translation validation}
Translation validation~\citep{Pnueli1998,Necula2000} checks each run of a compiler, comparing one source program with the generated target instead of proving the compiler correct once and for all. Safety of a proposed fusion is an instance of this question, and our classification measures its cost for finite-state pipelines.

\paragraph{Effectful comprehensions and stateful streams}
\citet{Saarikivi2017} compose symbolic transducers to fuse effectful comprehensions; their composition combines the registers and initial values of the components. \citet{Kiselyov2026} give a calculus and a normalisation procedure for stateful streams, including programmer-defined state shared across a pipeline. In their stream semantics, processing the current element and passing the state to the continuation already fix the interleaved order of execution. In our source program, one whole list traversal finishes and passes its final state to the next, and the question is whether this order may be replaced by the interleaved one.

\paragraph{Algebraic laws for effect handlers}
\citet{YangWu2021} derive sufficient conditions on handler clauses for fusing combinations of effect handlers and analyse commutative and distributive interactions of effects. Such conditions cover whole classes of computations. We fix the tables of the stages and decide exact equality for them; Theorem~\ref{thm:pairwise} shows that a compositional premise of this kind cannot be replaced by checking the conclusion for every pair of stages.

\paragraph{Automaton semigroups and groups}
The action of a Mealy machine on words connects the composition of traversals with automaton semigroups. \citet{DAngeli2017} study the complexity of word problems and exponentially long distinguishing words in these structures, and \citet{WaechterWeiss2023} prove hardness for a fixed group over a binary alphabet, both for ordinary and for compressed inputs. Our prefix lifting makes every lifted generator fix both one-letter words when started at \(\idle\) while it keeps the group action on longer words; resets then make the target output equal to the input and align the final states of both schedules. This step transfers their theorems on word problems to fusion.

\paragraph{One-way implementations of transducers}
Safety of the target schedule and the existence of some one-way implementation of the source function are different questions. Sequentiality and resource minimisation for finite transducers have their own characterisations and algorithms~\citep{Filiot2016,Baschenis2016}. Proposition~\ref{prop:stream-space} gives a two-stage source function that needs growing storage under an append-only streaming interface.

\section{Conclusion}
\label{sec:conclusion}

We asked how hard it is to decide whether a given pipeline of stateful list traversals may be fused into one traversal. For finite tables the question has an exact finite criterion, and its complexity is determined by the number of stages, the information carried by the elements and the use of sharing. With a fixed number of stages the check is a reachability problem in \(\NL\), and breadth-first search returns a shortest counterexample. With a fixed state set and binary elements, safety of an explicit pipeline is as hard as the word problem of a fixed automaton group, which makes it \(\PSPACE\)-complete, and sharing raises this to \(\EXPSPACE\). With singleton elements, sharing costs nothing and the problem stays \(\coNP\)-complete.

For a fusion rule in a compiler or verifier, the results have three consequences. First, the rule must state its convention on the initial state: equality at one initial state justifies the rewrite only for callers that initialise the state, while replacement in arbitrary stateful contexts needs equality at every initial state. Second, the rule must compare both components of the result: the example in the introduction differs only in the returned list, and the four-state example of Theorem~\ref{thm:pairwise} differs only in the final state. Third, testing all lists up to a fixed length, checking that the bodies commute, and checking pairs of stages all fail to validate fusion; a sound rule needs either a premise that holds for every part of the pipeline, such as a commutative effect or disjoint components of the state, or an exact check, whose cost the classification makes explicit.

Three questions remain open. The first is the lower bound for uniform safety of two-stage pipelines: Theorem~\ref{thm:nl} places it in \(\NL\), but our reduction uses a third stage to reset the state. The second is the complexity for a fixed state set and binary elements when the library is part of the input but the number of stages is not fixed; our lower bounds use one specific library, and the upper bound is \(\PSPACE\). The third concerns stages that may emit zero or several elements per input element, as in filters and flat maps. For such stages the two schedules no longer align positions, so the automata of Section~\ref{sec:graph-automata} do not apply, and we do not know whether safety is decidable.

\section*{Conflicts of interest}

None.

\section*{Funding}

This research received no specific grant from any funding agency in the public, commercial or not-for-profit sectors.

\section*{Data availability statement}

The Python programs that implement the search of Proposition~\ref{prop:bfs} and perform the enumerations of Propositions~\ref{prop:census} and~\ref{prop:pairwise-census} are available from the corresponding author on request.

\bibliographystyle{ACM-Reference-Format}
\bibliography{references}

\end{document}